\documentclass[pra,reprint,superscriptaddress,floatfix,aps,bibnotes]{revtex4-2}
\usepackage{amsmath}
\usepackage{amsfonts}
\usepackage{graphicx}

\usepackage{adjustbox}

\newlength{\plotW}
\newlength{\plotH}
\newlength{\vgap} 

\usepackage{physics}
\usepackage[none]{hyphenat}   
\usepackage{float}
\usepackage[usenames]{color}
\usepackage{xcolor}
\usepackage[colorlinks,linktocpage,bookmarks=false,
citecolor=blue,linkcolor=red,urlcolor=blue]{hyperref}
\usepackage{hyperref}
\usepackage{cleveref}  
\usepackage[utf8]{inputenc}
\usepackage[T1]{fontenc}

\makeatletter
\let\orig@make@capt@title\@make@capt@title
\renewcommand\@make@capt@title[2]{\hspace*{1em}\orig@make@capt@title{#1}{#2}}
\makeatother

\usepackage{tikz}
\usetikzlibrary{arrows.meta}

\newcommand{\plotpanel}[2]{%
  \begin{tikzpicture}
    \IfFileExists{#1}{%
      \node[anchor=south west, inner sep=0] (img) at (0,0)
        {\includegraphics[width=\linewidth]{#1}};
    }{%
      \node[anchor=south west, inner sep=0, draw=black!40, fill=black!5,
            minimum width=\linewidth, minimum height=\plotH,
            font=\small\ttfamily, text=black!60] (img) at (0,0)
        {\detokenize{#1} not found};
    }
    \node[anchor=north west, font=\small\bfseries] at (img.north west) {#2};
  \end{tikzpicture}%
}

\def\be{\begin{equation}} \def\ee{\end{equation}}
\def\bea{\begin{eqnarray}} \def\eea{\end{eqnarray}}

\begin{document}


\title{Quantum phase estimation with discrete time crystals and quasicrystals}

\author{Subhajit Podder}

\affiliation{Harish-Chandra Research Institute, a CI of Homi Bhabha National Institute, Chhatnag Road, Jhunsi, Allahabad 211019}
\affiliation{Homi Bhabha National Institute, Training School Complex, Anushakti Nagar, Mumbai 400 094, India}

\author{Sk Anisur}

\affiliation{Harish-Chandra Research Institute, a CI of Homi Bhabha National Institute, Chhatnag Road, Jhunsi, Allahabad 211019}
\affiliation{Homi Bhabha National Institute, Training School Complex, Anushakti Nagar, Mumbai 400 094, India}

\author{Sayan Choudhury}
\email[]{sayanchoudhury@hri.res.in}
\affiliation{Harish-Chandra Research Institute, a CI of Homi Bhabha National Institute, Chhatnag Road, Jhunsi, Allahabad 211019}
\affiliation{Homi Bhabha National Institute, Training School Complex, Anushakti Nagar, Mumbai 400 094, India}

\date{\today}

\begin{abstract}

The periodically driven Lipkin–Meshkov–Glick (LMG) model supports a range of discrete time crystal (DTC) and discrete time quasicrystal (DTQC) phases. We investigate their potential as resources for quantum phase estimation. Starting from a fully \(+\hat{x}\)-polarized spin state, we numerically evolve the system under the kicked dynamics and subsequently encode an unknown phase through a collective rotation about the \(x\) axis. At long times, the quantum Fisher information (QFI) exhibits quadratic scaling with system size at DTC phase boundaries as well as within the DTQC and chaotic regimes. Remarkably, probes prepared in the DTQC regime exhibit higher sensitivity than those prepared in the extended chaotic regime over a broad range of driving parameters. Using Husimi distributions and phase-space participation ratios, we relate this enhancement to the confinement of the evolved states to narrow equatorial bands in the DTQC phase. Our results demonstrate that robust nonergodic dynamics can support Heisenberg scaling in quantum phase estimation and yield greater sensitivity than chaotic dynamics.
\end{abstract}

\maketitle
\section{Introduction} 
\label{sec:Intro}
Quantum sensing~\cite{RevModPhys.89.035002, agarwal2025quantum} uses quantum probes to estimate weak magnetic fields~\cite{PhysRevA.109.L050203, moon2026sensing}, resolve frequency shifts in atomic clocks~\cite{pedrozo2020entanglement, PhysRevA.54.R4649}, and detect small collective spin rotations~\cite{PhysRevLett.116.053601, colombo2022time, PhysRevA.47.5138, ma2011quantum}. The central figure of merit is the quantum Fisher information (QFI) \(F_Q\), which quantifies how strongly the probe state changes under a small variation of the parameter \(\phi\) to be estimated and, through the quantum Cram\'er--Rao bound \(\Delta\phi \geq 1/\sqrt{\nu F_Q}\) for \(\nu\) repetitions, sets the ultimate attainable precision~\cite{PhysRevLett.72.3439, HELSTROM1967101, paris2009quantum,  PhysRevA.85.022321, toth2014quantum}. For a collective rotation of \(N\) spin-\(\tfrac12\) particles in a separable state, \(F_Q \leq N\), so the uncertainty is bounded by the standard quantum limit (SQL) \(\Delta\phi \propto N^{-1/2}\). Entangled probes can surpass this limit: in the optimal case \(F_Q \propto N^2\), yielding \(\Delta\phi \propto N^{-1}\), i.e., Heisenberg scaling in system size~\cite{giovannetti2011advances, PhysRevA.85.022321,RevModPhys.90.035005}.

Preparing such entangled probe states is, however, experimentally demanding, which has motivated intensive efforts to develop alternative protocols for quantum-enhanced metrology. Driven quantum systems offer one such route, since the drive itself can dynamically generate metrologically useful correlations~\cite{PhysRevX.10.031003, gao2025signal, PhysRevA.103.023309, montenegro2408review, PhysRevLett.127.080504}. Chaotic dynamics, in particular, enables quantum-enhanced sensing without fine-tuned parameters~\cite{fiderer2018quantum, sharma2026quantum}. However, when the parameter is imprinted through the chaotic evolution itself, the QFI can reach Heisenberg scaling~\cite{PhysRevX.6.041044,shi2025quantum}. Conversely, protocols that do achieve Heisenberg scaling with regular dynamics - such as quantum resonances~\cite{vhx7-gbpt,lkrt-lvng} and Floquet criticality~\cite{PhysRevResearch.2.033070,PhysRevB.111.125159,hym6-j655, PhysRevA.78.042105, PhysRevX.8.021022, PhysRevLett.124.120504, PhysRevLett.126.010502}, rely on fine-tuned parameters. Thus, at present, robustness against parameter variations appears to come from chaos, while Heisenberg scaling with regular dynamics requires fine-tuning. These observations raise a natural question: can Heisenberg-scaled sensing be achieved without fine-tuning in a non-chaotic phase?

In this work, we address this question affirmatively, starting from a fully $+\hat{x}$-polarized state in the LMG model \cite{PhysRevLett.99.050402, PhysRevLett.93.237204, PhysRevE.78.021106}. We use a period-blind order parameter \cite{PhysRevB.108.L140102} to identify the dynamical regimes and examine the finite-size scaling along cuts at fixed driving period. For the evolved state, we quantify its sensitivity to phase estimation through \(F_Q^{}=4\,\mathrm{Var}(\hat{S}_x)\). We find \(F_Q^{}\propto N^2\), Heisenberg scaling in $N$ along the DTQC regime, including in intervening chaotic layers. Strikingly, the quadratic scaling persists at finite detunings, i.e., away from criticality, which can be useful for state preparation purposes \cite{PhysRevLett.116.053601,RevModPhys.90.035006,PhysRevA.103.023309,li2023improving,kobrin2024universal,vhx7-gbpt,bzcf-gm89,32n5-mhk1,bao2024creating}. We analyze cuts that enter a chaotic regime directly. We use Husimi distributions and the phase-space participation ratio to characterize differences among the DTQC phases.  

This work is organized as follows. In Sec.~\ref{sec:Model} we introduce the kicked LMG model, the driving protocol, and its phase diagram. Section~\ref{sec:Brief_sen} briefly outlines the quantum phase estimation framework and the QFI. In Sec.~\ref{sec:DTC_phase}, we present our main results on the finite-size scaling of the QFI and characterize the phase-space structure of the evolved probe states, and conclude with a summary of our results and an outlook for future work in Sec.~\ref{sec:summary}.

\begin{figure*}[!t]
  \centering
  \input{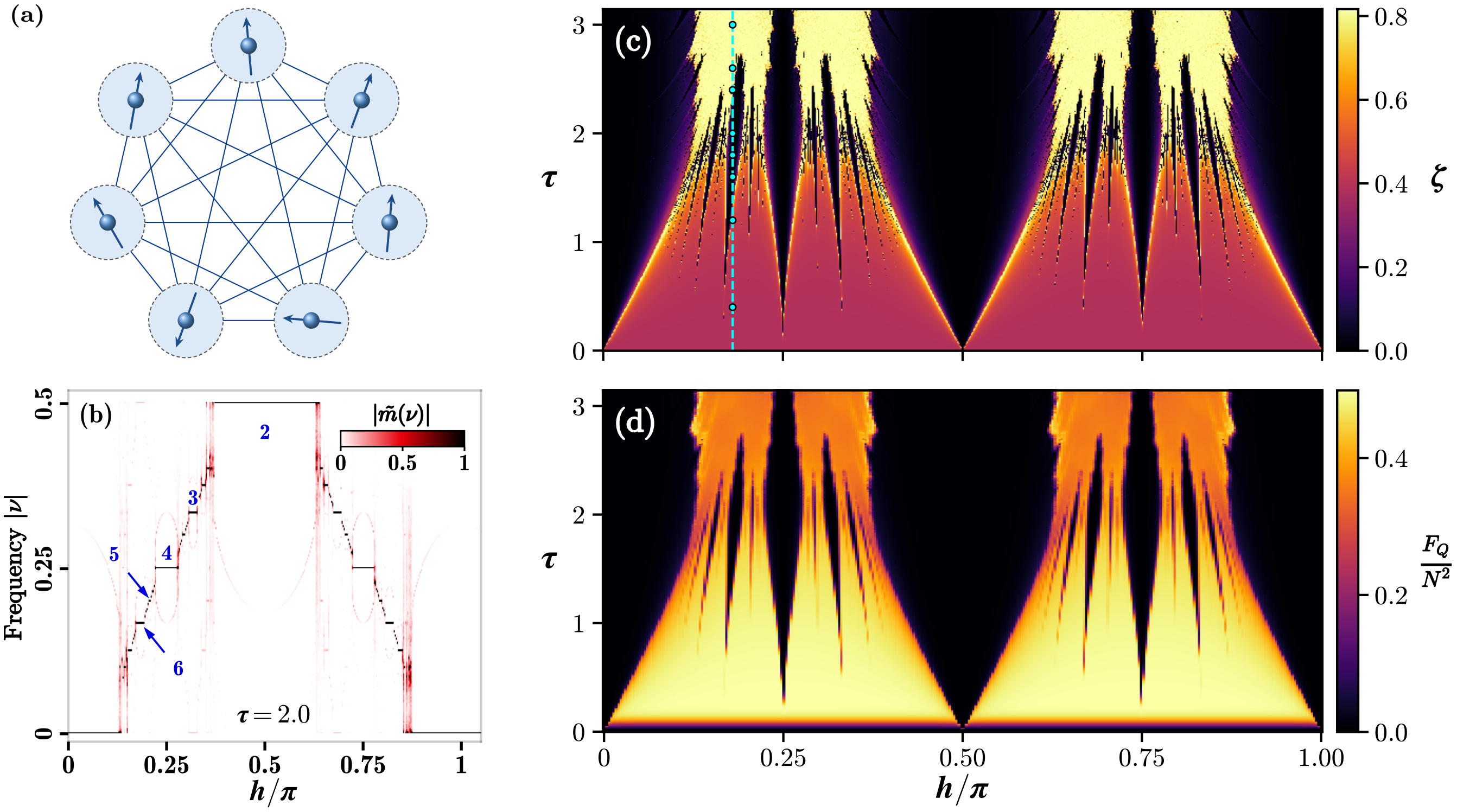}
  \caption{(a) Schematic diagram of the all-to-all interacting Lipkin-Meshkov-Glick (LMG) model.
           (b) Fourier spectrum of the stroboscopic magnetization ($m_x$) in the semiclassical limit for $\tau = 2.0$, starting from the fully $+\hat{x}$-polarized initial state ($m_x = 1$). Several DTC phases are indicated by their corresponding plateaus.
           (c) Density plot of the period-blind order parameter \(\zeta\) in the \((h/\pi,\tau)\) plane with $n_{\max}=2400$ and $\delta h = 2 \times 10^{-4}$. The vertical line that passes through the 6-DTC region marks the $\tau$ values at $h=0.18\pi$ used for the Husimi and participation ratio calculations.
           (d) Density plot of the normalized QFI, 
           \(F_Q/N^2\), in the same parameter plane for \(N=5000\). Both \(\zeta\) and \(F_Q/N^2\) remain small in the DTC regions.}
  \label{fig:1}
\end{figure*}

\section{Model, Drive, and Phase Diagram}
\label{sec:Model}
We study a driven LMG chain describing the dynamics of $N$ spin-$1/2$ particles mutually interacting through an infinite-range Ising interaction subjected to a time-dependent transverse magnetic field:
\begin{equation}
  H = -\frac{2J}{N}\sum_{i>j}^{N}\hat{S}_x^{i}\hat{S}_x^{j}
      + 2h\,\sum_{n \in \mathbb{Z}}\delta(t-n\tau)\sum_{i}\hat{S}_z^{i},
  \label{eq:H_spin}
\end{equation}
where $N$, $J$, $h$, and $\tau$ are the total number of spins, interaction strength, transverse kick strength, and driving period, respectively, and $n \in \mathbb{Z}$ counts the number of driving periods (kicks), corresponding to stroboscopic times $t = n\tau$. $\hat{S_a^{i}} = \frac{1}{2}\hat{\sigma}_a^{i}$ $(a = x, y, z)$, where $\hat{\sigma}_a^{i}$ are the Pauli matrices. In the rest of this work, we primarily analyze the time evolution of the system from the fully $+\hat{x}$-polarized initial state. We work in the $S=N/2$ spin sector and we set $J=1$. 


The driven LMG model hosts different kinds of DTCs \cite{PhysRevB.95.214307, pizzi2021higher, PhysRevLett.116.250401, PhysRevLett.117.090402, sacha2018time, else2020discrete, RevModPhys.95.031001, PhysRevLett.127.090602, rahaman2024time}, and transitions from one DTC to another through chaotic as well as DTQC phases \cite{PhysRevB.108.L140102, PhysRevLett.123.150601, PhysRevB.99.220303, PhysRevLett.120.070602, PhysRevX.15.011055}. To study the behaviors, the period-blind order parameter (PBOP) is defined \cite{PhysRevB.108.L140102}:
\begin{equation}
  \zeta^2 = \frac{1}{n_{\max}}\sum_{n=0}^{n_{\max}}
  \big[m_{x,n}(h+\delta h) - m_{x,n}(h)\big]^2
  \label{eq:zeta}
\end{equation}
in the limit of $\delta h \to 0$, $n_{\max} \to \infty$ and $n_{\max}\,\delta h = O(1)$ fixed. $m_{x,n} \equiv m_x =\frac{1}{N}\sum_{j}\langle\hat{\sigma}_x^{j}\rangle=\frac{2\langle\hat{S}_x\rangle}{N}$ is the average x-magnetization and $m_x$ is measured at stroboscopic times $n\tau$. For chaotic dynamics, $\zeta^2$ grows rapidly due to its salient sensitive dependence on initial conditions and saturates to a high value (peaked around $2/3$) [Fig.~\ref{fig:1}(c)]. On the other hand, for DTCs the system hops between regular islands in phase space, leading to a small value of $\zeta^2$, and in the quasi-periodic phase it picks value of $\zeta \gtrsim 0.36$ \cite{PhysRevB.108.L140102}.

To study the metrological feature of this phase transition of DTCs through chaotic and DTQC phases, we employ the QFI \cite{PhysRevA.85.022321, PhysRevLett.102.100401}, 
\begin{equation}
\begin{aligned}
F_Q = 4\left[\langle \hat{S}_x^2 \rangle_{n} - \langle \hat{S}_x \rangle^2_{n}\right] 
    = 4\,\mathrm{Var}(\hat{S}_x).
\end{aligned}
\label{eq:QFI}
\end{equation}
In Fig.~\ref{fig:1}(d), we are getting similar behavior as in Fig.~\ref{fig:1}(c). We noticed that a high amount of QFI is generated when leaving the ordered phases, which can be used for quantum-enhanced sensing. We then take various horizontal cuts of Fig.~\ref{fig:1}(d) and study the scaling of the QFI for two kinds of transitions, one at the transition point and another for the detuned case. The phase diagram guides our choice of kick strengths at and away from the phase boundaries. In the next section, we describe the phase-imprinting and estimation protocol.

\begin{figure*}[tp]
  \centering
  \input{Figure_2/Table_fig_2_tikz.tex}
  \caption{(a), (b) Running average of $F_Q/N^2$ as a function of the number of driving periods $n$ at $\tau = 0.4$ for the 2-DTC transition points and detuned values of $h$, respectively. The running average at each $n$ is taken over the window $n \pm 50$, with the unaveraged stroboscopic fluctuations shown in fainter color behind the solid curves. (c) Time-averaged $F_Q/N^2$ versus $h/\pi$, averaged over $1200 \le n \le 2400$ for the same $\tau$. The curves for different system sizes $N$ collapse onto each other.}
  \label{Fig:2}

  \vspace{4mm}

  \input{Figure_3/fig3_table_tikz.tex}
  \caption{Running average of $F_Q/N^2$ as a function of the number of driving periods $n$ for $\tau = 1.2$ (top row) and $\tau = 3.0$ (bottom row), with $N = 1000$-$5000$. Panels (a), (e) show the 2-DTC transition points and (c), (g) the corresponding detuned points; panels (b), (f) show the 4-DTC transition points and (d), (h) the corresponding detuned points. As in Fig.~\ref{Fig:2}, the running averages are taken over the window $n \pm 50$, with the unaveraged stroboscopic fluctuations shown in fainter color behind the solid curves.}  
  \label{Fig:3}
\end{figure*}

\section{Brief Introduction to Phase Estimation}
\label{sec:Brief_sen}

The kicked evolution prepares the probe at fixed \(J\), \(h\) and \(\tau\). We then imprint the unknown phase \(\phi\) on the evolved state through a collective rotation about the \(x\) axis \cite{PRXQuantum.4.020314},
\begin{equation}
\lvert\psi_{n,\phi}\rangle
=e^{-i\phi \hat{S}_x}\lvert\psi_n(J,h,\tau)\rangle.
\label{eq:dtc-phase-encoding}
\end{equation}
In an \(\hat{S}_x\) eigenspace with eigenvalue \(\lambda_x\), the rotation contributes a factor \(e^{-i\lambda_x\phi}\). A probe with support on different eigenvalues therefore acquires relative phases that can be inferred from a suitable measurement. A weak field with a Hamiltonian \(b_x \hat{S}_x\) acting for a known duration \(T_{\mathrm{s}}\) would imprint \(\phi=b_xT_{\mathrm{s}}\). In this encoding, \(h\) and \(J\) control the probe preparation, and \(\phi\) is the parameter to estimate.

The pure-state QFI for the encoding in Eq.~\eqref{eq:dtc-phase-encoding} is \cite{PhysRevLett.72.3439, PhysRevA.85.022321} 
\begin{align}
F_Q(n;J,h,\tau)
&=4\bigl[\langle\partial_\phi\psi_{n,\phi}|
        \partial_\phi\psi_{n,\phi}\rangle
 -|\langle\psi_{n,\phi}|\partial_\phi\psi_{n,\phi}\rangle|^2\bigr]
 \nonumber\\
&=4\bigl(\langle \hat{S}_x^2\rangle_n-\langle \hat{S}_x\rangle_n^2\bigr).
\label{eq:dtc-qfi}
\end{align}

For a locally unbiased estimator \(\hat{\phi}\) based on \(\nu\) independent repetitions, the classical and quantum Cram\'er--Rao bounds give
\begin{equation}
\Delta\hat{\phi}\geq\frac{1}{\sqrt{\nu F_C}}
\geq\frac{1}{\sqrt{\nu F_Q}},
\label{eq:dtc-qcrb}
\end{equation}
where \(F_C\) is the classical Fisher information (CFI) of the chosen measurement. For the collective generator \(\hat{S}_x\), separable probes satisfy \(F_Q\leq N\), and the eigenvalue range of \(S_x\) gives the general upper bound \(F_Q\leq N^2\). A GHZ state built from the two extremal \(\hat{S}_x\) eigenstates attains the latter bound \cite{PhysRevLett.102.100401, PhysRevA.85.022321}.

In previous works \cite{hym6-j655}, it has been shown that when one goes from the DTC phase to a
non-DTC or chaotic phase, one obtains a very high value of QFI, which enhances sensing by
beating the SQL. As discussed in the previous section, transitions between DTC and non-DTC phases fall into two cases: one through a fully chaotic regime for higher $\tau$ values and another through a DTQC phase for lower values of $\tau$. In the next section, we examine how the QFI scales with system size at and away from time-crystal boundaries, comparing the route toward the DTQC regime with the direct transition into extended chaos.

\section{Probe state preparation for Phase estimation}
\label{sec:DTC_phase}

\subsection{QFI scaling at and away from DTC boundaries}
\label{subsec:qfi_scaling}
At fixed driving period $\tau$, we compare the QFI of probes prepared at DTC boundaries with that of probes prepared at nearby kick strengths outside the DTC region. We identify the transition points at the DTC boundaries from the PBOP, as detailed in Appendix~\ref{app:Transtion_points}. The labels
(L) and (R) refer to the left and right boundaries. We compare \(F_Q/N^2\) for \(N=1000,2000,3000,4000,\) and \(5000\). In the time traces [Figs.~\ref{Fig:2}(a), \ref{Fig:2}(b), and~\ref{Fig:3}], the faint traces show the stroboscopic values of \(F_Q/N^2\), and the solid curves show their running averages. At the $n$-th kick, the averaging window extends from \(n-50\) to \(n+50\).

At \(\tau=0.4\), we examine both boundaries of the 2-DTC region along the route toward DTQC phases. At the transition points [Fig.~\ref{Fig:2}(a)], the running averages rise rapidly and approach a common late-time value, with fluctuations that remain visible in the stroboscopic results. At the detuned points
[Fig.~\ref{Fig:2}(b)], the late-time value is higher and the fluctuations are smaller. Larger systems take more kicks to reach this plateau. The time average in Fig.~\ref{Fig:2}(c) shows that the curves for different \(N\) also overlap over broad intervals of \(h\) away from the DTC boundaries. 

At \(\tau=1.2\), the running averages for different \(N\) approach similar late-time values at the boundaries of both the 2-DTC and 4-DTC regions [Figs.~\ref{Fig:3}(a) and~\ref{Fig:3}(b)], with larger stroboscopic fluctuations at the 4-DTC boundaries. At the detuned points [Figs.~\ref{Fig:3}(c) and~\ref{Fig:3}(d)], the running averages again agree closely across system sizes, consistent with quadratic scaling over the sizes studied, and the fluctuations are smaller than at the corresponding transition points. At \(\tau=3.0\), the DTC regions give way directly to extended chaos. At the transition points
[Figs.~\ref{Fig:3}(e) and~\ref{Fig:3}(f)], the running averages depend more strongly on \(N\), and the stroboscopic traces show larger fluctuations. At the detuned points [Figs.~\ref{Fig:3}(g) and~\ref{Fig:3}(h)], the running averages for different sizes are closer together. The fluctuations remain more pronounced near the 4-DTC boundaries than near the 2-DTC boundaries. 
\begin{figure}[h]
  \centering
  \includegraphics[width=\columnwidth]{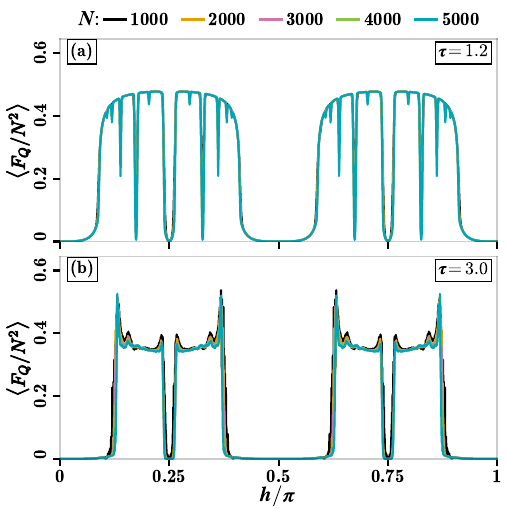}
  \caption{Time-averaged $F_Q/N^2$ as a function of the kick strength $h/\pi$ for N=1000-5000 at (a)~$\tau=  1.2$ and (b)~$\tau=3.0$, computed over $1200 \leq n \leq 2400$ driving periods.}
  \label{Fig:4}
\end{figure}

\begin{figure*}[!t]
  \centering
  \includegraphics[width=\textwidth]{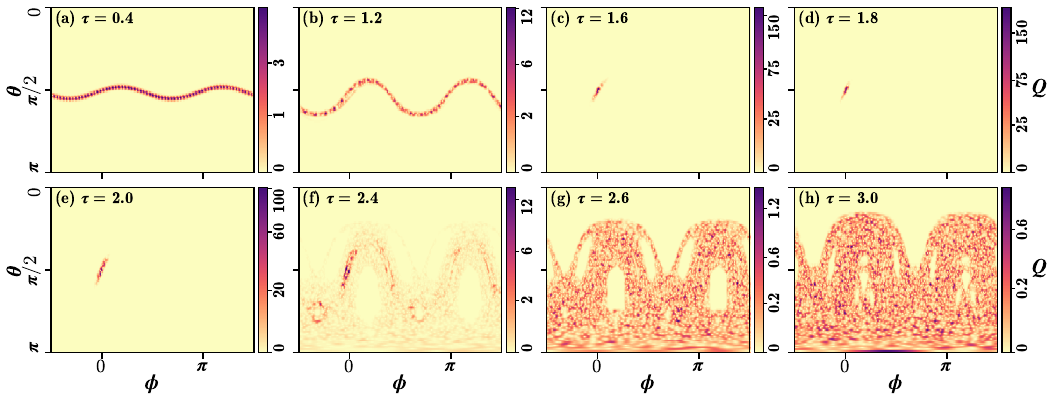}
  \caption{Husimi distribution $Q(\theta, \phi)$ of the evolved state after $n = 1200$ driving periods for $N = 5000$ and $h = 0.18\pi$ at different values of the driving period $\tau$.}
  \label{Fig:5}
\end{figure*}

Figure~\ref{Fig:4} shows \(F_Q/N^2\) averaged over \(1200\leq n\leq2400\) as a function of $h/\pi$. For \(\tau=1.2\), the curves overlap over broad intervals where the normalized QFI is large.  For \(\tau=3.0\), the normalized QFI peaks near the DTC boundaries and decreases with detuning into extended chaos, settling onto a lower plateau ($F_Q/N^2 \approx 0.33\text{--}0.36$) where the curves remain close across system sizes - consistent with the isotropic chaotic scale in the symmetric sector~\cite{shi2025quantum}. Along the DTQC phases, the persistence of large, nearly size-independent \(F_Q/N^2\) at finite detunings gives more flexibility in choosing the kick strength for probe preparation.

\subsection{Phase-space structure of the evolved probes}
\label{subsec:phase_space}
To characterize the evolved probes across the DTQC, 6-DTC, and extended chaotic regimes, we vary the driving period $\tau$ at fixed kick strength \(h=0.18\pi\) [Fig.~\ref{fig:1}(c)]. We describe the state
\(\lvert\psi_n\rangle\) after \(n\) kicks by its Husimi distribution,
\begin{equation}
    Q(\theta,\phi)
    = \frac{2j+1}{4\pi}
      \bigl|\langle\theta,\phi\mid\psi_n\rangle\bigr|^2,
    \qquad
    \int Q(\theta,\phi)\,d\Omega = 1,
\end{equation}
where \(j=N/2\), \(d\Omega=\sin\theta\,d\theta\,d\phi\), and
\(\lvert\theta,\phi\rangle =
e^{-i\phi \hat{S_z}}e^{-i\theta \hat{S_y}}\lvert j,j\rangle\) is the spin coherent state pointing along \((\theta,\phi)\). We quantify the spread of \(Q\) over the Bloch sphere using the participation ratio (PR)
\begin{equation}
    \mathrm{PR}
    = \left[4\pi \int Q^2(\theta,\phi)\,d\Omega\right]^{-1}.
\end{equation}
For a spin coherent state,
\(\mathrm{PR}=(4j+1)/(2j+1)^2\simeq 2/N\), while a uniform distribution gives \(\mathrm{PR}=1\).

Figure~\ref{Fig:5} shows the Husimi distributions for \(N=5000\) after \(n=1200\) kicks. At the DTQC points \(\tau=0.4\) and \(1.2\), the distributions form narrow bands near the equator and extend over a wide range of azimuthal angles. In the 6-DTC region, at \(\tau=1.6\), \(1.8\), and \(2.0\), the distributions are concentrated near \(+\hat{x}\). At \(\tau=2.4\), near the boundary with extended chaos, a peak remains near \(+\hat{x}\), with weaker weight spread over a larger area. In the extended chaotic regime, at \(\tau=2.6\) and \(3.0\), the distributions occupy a large portion of the sphere.

\begin{figure}[h]
  \centering
  \includegraphics[width=\columnwidth]{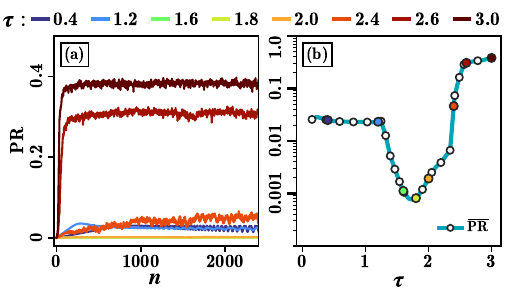}
  \caption{(a) Phase-space participation ratio (PR) as a function of the number of driving periods $n$ for $N = 5000$ and $h = 0.18\pi$ at different values of the driving period $\tau$. (b) Time-averaged participation ratio $\overline{\mathrm{PR}}$, computed over $1200 \le n \le 2400$, as a function of $\tau$ on a logarithmic scale. The colored points mark the values of $\tau$ shown in panel (a).}
  \label{Fig:6}
\end{figure}

The time dependence in Fig.~\ref{Fig:6}(a) shows that the PR remains small but finite at the DTQC points and close to zero inside the 6-DTC region. At \(\tau=2.4\), it rises above the values at the DTQC points. At \(\tau=2.6\) and \(3.0\), it grows rapidly and fluctuates around much larger values. The average over \(1200\leq n\leq2400\) [Fig.~\ref{Fig:6}(b)] has a pronounced minimum in the
6-DTC region. In extended chaos, the average PR is about an order of magnitude larger than in the DTQC regime. The narrow DTQC bands extend across spin orientations with both positive and negative projections along \(x\). This spread is consistent with the large fluctuations in \(S_x\) that underlie the phase sensitivity of these probes.

The phase-space structure of the evolved probes provides a
simple explanation for the enhanced sensitivity in the DTQC
regime. While the PR quantifies the extent of phase-space
occupation, the QFI is determined by the fluctuations of the
spin component along the encoding axis. To make this
connection explicit, we define $u=\sin\theta\cos\phi$ and
$\langle f\rangle_Q=\int f(\theta,\phi)Q(\theta,\phi)d\Omega$.
Using the properties of spin coherent states, we obtain
\begin{align}
\langle \hat{S}_x\rangle
&=(j+1)\langle u\rangle_Q,\\
\langle \hat{S}_x^2\rangle
&=\frac{j+1}{2}\left[(2j+3)\langle u^2\rangle_Q-1\right].
\end{align}
Consequently, in the large-$N$ limit, the normalized QFI
takes the form
\begin{equation}
\frac{F_Q}{N^2}
=\langle u^2\rangle_Q-\langle u\rangle_Q^2
+\mathcal{O}(N^{-1}).
\end{equation}
In the DTQC regime, the Husimi distribution is confined to
a narrow band around the equator, such that
$\sin\theta\simeq 1$. Approximating the distribution as
uniform in the azimuthal angle, we obtain
\begin{equation}
\frac{F_Q}{N^2}\simeq
\frac{1}{2\pi}\int_0^{2\pi}\cos^2\phi\,d\phi
=\frac{1}{2}.
\end{equation}
In contrast, for a probe whose Husimi distribution is
approximately isotropic, as expected in the extended
chaotic regime, we obtain
\begin{equation}
\frac{F_Q}{N^2}\simeq
\frac{1}{4\pi}\int \sin^2\theta\cos^2\phi\,d\Omega
=\frac{1}{3},
\end{equation}
consistent with the chaotic benchmark in the
permutation-symmetric sector~\cite{PhysRevX.6.041044}.
Thus, despite occupying a considerably smaller fraction
of the Bloch sphere, the DTQC probes can exhibit larger
spin fluctuations along the encoding axis and consequently
a higher sensitivity to collective rotations about the
$x$ axis. Deviations from these limiting values can arise
from the finite polar width and nonuniform azimuthal
distribution of the Husimi bands, as well as incomplete
exploration of the Bloch sphere in the chaotic regime.

The time-averaged \(F_Q/N^2\) is large near the DTC boundaries along both routes. When the DTC phase gives way directly to extended chaos [Fig.~\ref{Fig:4}(b)], it peaks near the boundary and decreases as \(h\) is detuned. Along the DTQC phase [Figs.~\ref{Fig:2} and~\ref{Fig:4}(a)], \(F_Q/N^2\) remains large at finite detunings. The curves for different system sizes agree closely at the selected boundary and detuned points, consistent with \(F_Q\propto N^2\). The DTQC phase route thus gives more flexibility in choosing the kick strength for probe preparation.

\section{Summary and Outlook}
\label{sec:summary}
We prepare many-body probes for quantum phase estimation by evolving a fully \(+\hat{x}\)-polarized initial state under the dynamics of the kicked
Lipkin-Meshkov-Glick model. We then imprint the phase to be estimated on the resulting probe state through a collective rotation about the \(\hat{x}\) axis. Along the route from DTC toward the DTQC phase, the QFI is consistent with \(F_Q\propto N^2\) at selected phase boundaries and at finite detunings in the kick strength. The persistence of quadratic QFI scaling at these detuned points shows that probes prepared away from the phase boundary can support Heisenberg scaling in phase estimation. Moreover, at $\tau = 0.4$ and $1.2$, the detuned points exhibit smaller late-time fluctuations in $F_Q/N^2$ than the corresponding boundary points, making the probe sensitivity less dependent on the exact number of preparation kicks.

We also examine this behavior with a cut where the DTC phases give way directly to extended chaos ($\tau = 3.0$). Along this route, the boundary dynamics exhibit stronger finite-size dependence and fluctuations, most notably at the 4-DTC boundary, while detuning into extended chaos reduces the normalized QFI to a lower plateau that remains close across the system sizes studied.  At fixed kick strength \(h=0.18\pi\), the Husimi distributions and the phase-space participation ratio reveal how the probe state changes with the driving period. Probes prepared in the DTQC phase are distributed along narrow bands on the Bloch sphere, whereas probes in the extended chaotic regime occupy a much larger portion of the sphere.

Our analysis identifies the geometry of the Husimi
distribution as the origin of the enhanced sensitivity
in the DTQC regime. An interesting open question is how
the underlying quasiperiodic dynamics determines the
width and azimuthal structure of these bands. Furthermore, it would be intriguing to explore whether the DTQC phase in other models can be harnessed for Heisenberg-scaled phase estimation.

\section*{Acknowledgements}
SC acknowledges funding under the Government of India’s National Quantum Mission grant numbered DST/FFT/NQM/QSM/2024/3.

\appendix
\section{Selection of transition points at the phase boundaries}
\label{app:Transtion_points}
\begin{figure}[H]
  \centering
\includegraphics[width=\columnwidth]{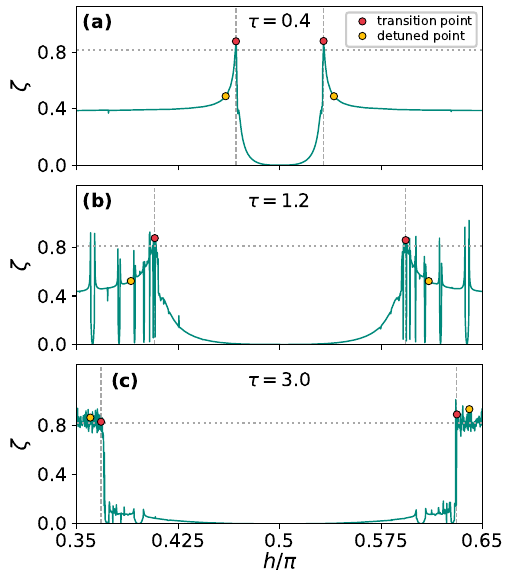}
\caption{Period-blind order parameter as a function of $h/\pi$ in the semiclassical limit for (a) $\tau = 0.4$, (b) $\tau = 1.2$, and (c) $\tau = 3.0$. Red and gold dots mark the 2-DTC transition points and the corresponding detuned points, respectively. The vertical dashed lines indicate the transition points, and the horizontal dotted line marks the chaotic value $\zeta = \sqrt{2/3}$.}
  \label{fig:7}
\end{figure}

Figure~\ref{fig:7} illustrates how we identify the transition points at the phase boundaries. As seen in Fig.~\ref{fig:1}(c), a chaotic layer always separates the DTC phase from the non-DTC phase. Within the chaotic regions, the values of $\zeta$ follow a Gaussian distribution peaked around $\sqrt{2/3}$~\cite{PhysRevB.108.L140102}. This value arises from the decorrelation of the two trajectories at $h$ and $h + \delta h$: each trajectory explores the Bloch sphere uniformly, so that $\langle m_x^2 \rangle = \langle m_y^2 \rangle = \langle m_z^2 \rangle = 1/3$ and $\langle m_{x,n}(h) m_{x,n}(h+\delta h) \rangle = 0$, yielding $\zeta^2 = \langle (m_{x,n}(h+\delta h) - m_{x,n}(h))^2 \rangle = 2/3$. Accordingly, we define the transition point as the value of $h$ at which $\zeta$, upon leaving the DTC region, first reaches this chaotic value $\sqrt{2/3}$. 

The red dots in Fig.~\ref{fig:7} mark these transition points, which are labeled as the left (L) and right (R) transition points in Figs.~\ref{Fig:2}(a), \ref{Fig:3}(a), and \ref{Fig:3}(e). The corresponding detuned points are shown as gold dots - detuned to the left of the (L) transition point and to the right of the (R) transition point and are used in Figs.~\ref{Fig:2}(b), \ref{Fig:3}(c), and \ref{Fig:3}(g).
\begin{figure}[h]
  \centering
\includegraphics[width=\columnwidth]{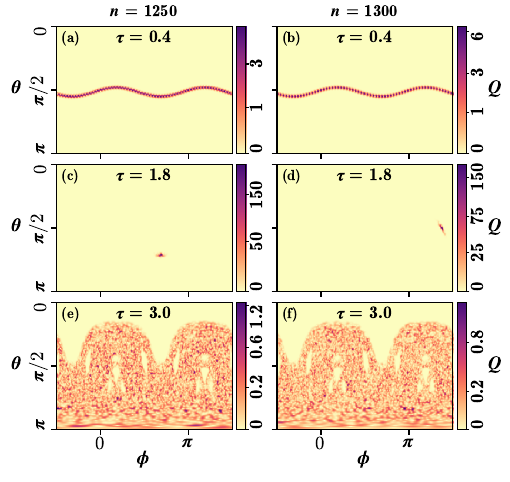}
\caption{Husimi distribution $Q(\theta, \phi)$ of the evolved state after $n = 1250$ (left column) and $n = 1300$ (right column) driving periods for $N = 5000$ and $h = 0.18\pi$ at (a), (b) $\tau = 0.4$, (c), (d) $\tau = 1.8$, and (e), (f) $\tau = 3.0$, starting from the fully $+x$-polarized initial state.}
  \label{fig:8}
\end{figure}

\section{Husimi distribution at different stroboscopic times}
\label{app:Husimi_different_time}
To verify that the phase-space structures discussed in Sec.~\ref{subsec:phase_space} are representative of the late-time dynamics rather than a particular stroboscopic snapshot, Fig.~\ref{fig:8} compares the Husimi distribution $Q(\theta,\phi)$ after $n = 1250$ (left column) and $n = 1300$ (right column) driving periods for the same parameters as in Fig.~\ref{Fig:5}. Across all three dynamical regimes, the qualitative structure of $Q(\theta,\phi)$ remains unchanged between the two times. In the DTQC regime at $\tau = 0.4$ [Figs.~\ref{fig:8}(a) and \ref{fig:8}(b)], the state remains confined to a narrow band near the equator at both values of $n$. In the 6-DTC regime at $\tau = 1.8$ [Figs.~\ref{fig:8}(c) and \ref{fig:8}(d)], the wavepacket hops to different positions on the Bloch sphere as expected for subharmonic motion, while remaining localized. Finally, in the extended chaotic regime at $\tau = 3.0$ [Figs.~\ref{fig:8}(e) and \ref{fig:8}(f)], the distribution remains broadly delocalized over a large fraction of the Bloch sphere. Thus, the characteristic phase-space features of each regime persist at late times. 

\section{Semiclassical calculation}
\label{app:semiclassical}
In the thermodynamic limit $N \to \infty$, the collective spin dynamics is described by the magnetization vector $\mathbf{m} = (m_x, m_y, m_z)$, where $m_a = 2\langle \hat{S}_a \rangle / N$ ($a = x, y, z$). The Floquet operator is the product of the interaction evolution and the transverse kick,
\begin{equation}
  U_F = e^{-i 2h \hat{S}_z}\, e^{-i\tau H_1}, \qquad H_1 = -\frac{J}{N}\hat{S}_x^2 .
\end{equation}
As $N \to \infty$, spin-spin correlations become negligible, $\langle \hat{S}_a \hat{S}_b \rangle \simeq \langle \hat{S}_a \rangle \langle \hat{S}_b \rangle$~\cite{PhysRevB.108.L140102}, and the Heisenberg equations of motion for $H_1$ close into
\begin{equation}
  \dot{m}_x = 0, \quad \dot{m}_y = J\, m_x m_z, \quad \dot{m}_z = -J\, m_x m_y .
\end{equation}
During the interaction interval $\tau$, $m_x$ is conserved and $\mathbf{m}$ rotates around the $x$ axis by an angle $-J m_x \tau$; at the end of the driving period, the kick rotates $\mathbf{m}$ around the $z$ axis by $2h$. The resulting stroboscopic map $\mathbf{m}_{n+1} = R_z(2h)\, R_x(-J m_{x,n}\tau)\, \mathbf{m}_n$ gives, for the $x$ component,
\begin{equation}
\begin{split}
  m_{x,n+1} = {}& \cos(2h)\, m_{x,n} - \sin(2h)\big[ m_{y,n}\cos(\alpha) \\
  & + m_{z,n}\sin(\alpha) \big],
\end{split}
\label{eq:mx_map}
\end{equation}
where $\alpha = J\tau m_{x,n}$. Starting from the initial state $\mathbf{m}_0 = (1, 0, 0)$ with $J = 1$, we obtain $m_{x,n}$, from which we compute the Fourier spectrum $|\tilde{m}(\nu)|$ in Fig.~\ref{fig:1}(b) and the period-blind order parameter in Eq.~(\ref{eq:zeta}) with $n_{\max} = 2400$ and $\delta h = 2 \times 10^{-4}$ in Fig.~\ref{fig:1}(c).

\bibliographystyle{apsrev4-2}
\bibliography{ref} 

\end{document}